\documentclass[journal=nalefd,manuscript=letter,keywords=true]{achemso}

\usepackage{amsmath,amssymb}
\usepackage{graphicx}
\usepackage{xcolor}
\usepackage{float}
\usepackage[version=4]{mhchem}
\usepackage[colorlinks,linkcolor=blue,citecolor=blue,urlcolor=blue]{hyperref}

\definecolor{Red}{RGB}{151,010,010}

\newcommand{\TaSe}{TaSe$_2$}
\newcommand{\NbSe}{NbSe$_2$}
\newcommand{\Tcdw}{T_{\mathrm{CDW}}}

\title{Ultrastrong Coupling of Two-Dimensional Plasmons to Charge-Density-Wave
Excitations in Monolayer \TaSe{} and \NbSe{}}

\author{Zahra Torbatian}
\email{z.torbatian@gmail.com}
\affiliation[IPM]{School of Quantum Physics and Matter, Institute for Research
in Fundamental Sciences (IPM), Tehran, Iran}
\author{Dino Novko}
\email{dino.novko@gmail.com}
\affiliation[IF Zagreb]{Centre for Advanced Laser Techniques, Institute of Physics, Zagreb, Croatia}

\begin{document}

\begin{abstract}
Charge-density-wave (CDW) order reconstructs the low-energy electronic
structure of metallic monolayers and creates interband transitions in the
mid-infrared, where two-dimensional (2D) plasmons reside. Using
first-principles current--current linear response calculations, we show that in
monolayer 1H-\TaSe{} and 1H-\NbSe{} these CDW-induced transitions hybridize
with the intrinsic 2D plasmon into spectrally resolved polariton branches.
The normalized coupling reaches $\eta\approx0.4$, deep in the
ultrastrong-coupling regime, without any cavity or resonator. The Rabi
splittings of 250 and 175~meV exceed the mean polariton linewidths, and
$\eta$ stays far above the ultrastrong threshold for all tested
representations of the CDW response. As the CDW distortion is reduced, the
polariton gap closes and the CDW-induced damping is suppressed, so that the
coupling is controlled by the CDW order. CDW reconstruction thus provides an
intrinsic route to ultrastrong plasmon coupling in atomically thin metals,
with opportunities for tunable mid-infrared nanophotonics.
\end{abstract}


Plasmon polaritons in two-dimensional (2D) materials confine electromagnetic fields below the diffraction limit and offer tunable optical responses \cite{Basov2016,Low2017}. Metallic transition-metal dichalcogenides (TMDs) are particularly attractive because their narrow $d$ bands and interband screening support slow, strongly confined plasmons \cite{Andersen2013,Cudazzo2013,daJornada2020,Torbatian2020}. Coupling these modes to other excitations produces hybrid dispersions and redistributes spectral weight \cite{Torma2015}. When the coupling $g$ becomes a substantial fraction of a reference mode frequency $\omega_0$, conventionally $g/\omega_0\gtrsim0.1$, the system enters the ultrastrong-coupling (USC) regime and a rotating-wave description can become inadequate \cite{FriskKockum2019}. Intrinsic coupling between excitations of the same crystal offers a route that does not require an external resonator, as illustrated by plasmon--phonon hybridization \cite{Settnes2017} and interband plasmon coupling in \ce{CsV3Sb5} \cite{Meng2025}.

Charge-density-wave (CDW) reconstruction creates low-energy interband transitions over the CDW gap that can provide such a coupling partner \cite{Rossnagel2011,Manzeli2017}. Its influence on plasmons is nevertheless material dependent: the negative dispersion of bulk TMD plasmons, initially linked to charge order \cite{vanWezel2011}, can arise from band-structure effects without CDW order \cite{Cudazzo2012,Faraggi2012,Cudazzo2014,Cudazzo2016}. In \ce{TiSe2}, experiments and theory reveal substantial changes in the electronic response across the transition \cite{Li2007,Kogar2017,Lin2022,Lian2019,Echeverry2026}, with prediction of the CDW--plasmon hybridization \cite{torbatian2024plasmon} and a tunable thermophotonic response \cite{Zhou2024} in the monolayer limit. In 2H-\TaSe{} films, infrared experiments found broadening and asymmetry associated with a CDW excitation near 270~meV, but no resolved anticrossing \cite{Song2021}. The remaining question is whether metallic monolayers support resolved hybrid modes with quantitatively large normalized coupling.

Monolayer 1H-\TaSe{} and 1H-\NbSe{} retain a $3\times3$ CDW \cite{Ryu2018,Ugeda2016,Xi2015}, with material-dependent sensitivity to thickness \cite{Lin2020,Calandra2009,Bianco2020}. Their EPC-driven reconstruction \cite{Weber2011,Lian2023} creates interband excitations within the energy range of the intrinsic 2D plasmon. Here, using a first-principles linear response electromagnetic framework \cite{Novko2016,Novko2017,torbatian2024plasmon}, we show that both monolayers host spectrally resolved plasmon--CDW polaritons with a normalized coupling $\eta\approx0.4$, deep in the ultrastrong regime and without any cavity, and with Rabi splittings of 250 and 175~meV that exceed the polariton linewidths. We show that this coupling is robust against the choice of representation of the CDW response, and that it is controlled by the CDW order: as the distortion decreases, the polariton gap closes and the CDW-induced damping is suppressed. This goes beyond the CDW-induced plasmon broadening observed so far \cite{Song2021} and identifies CDW reconstruction as an intrinsic source of ultrastrong coupling in 2D metals.


\paragraph{Electronic structure and lattice instability.}

\begin{figure}[!tbp]
\centering
\includegraphics[width=\textwidth]{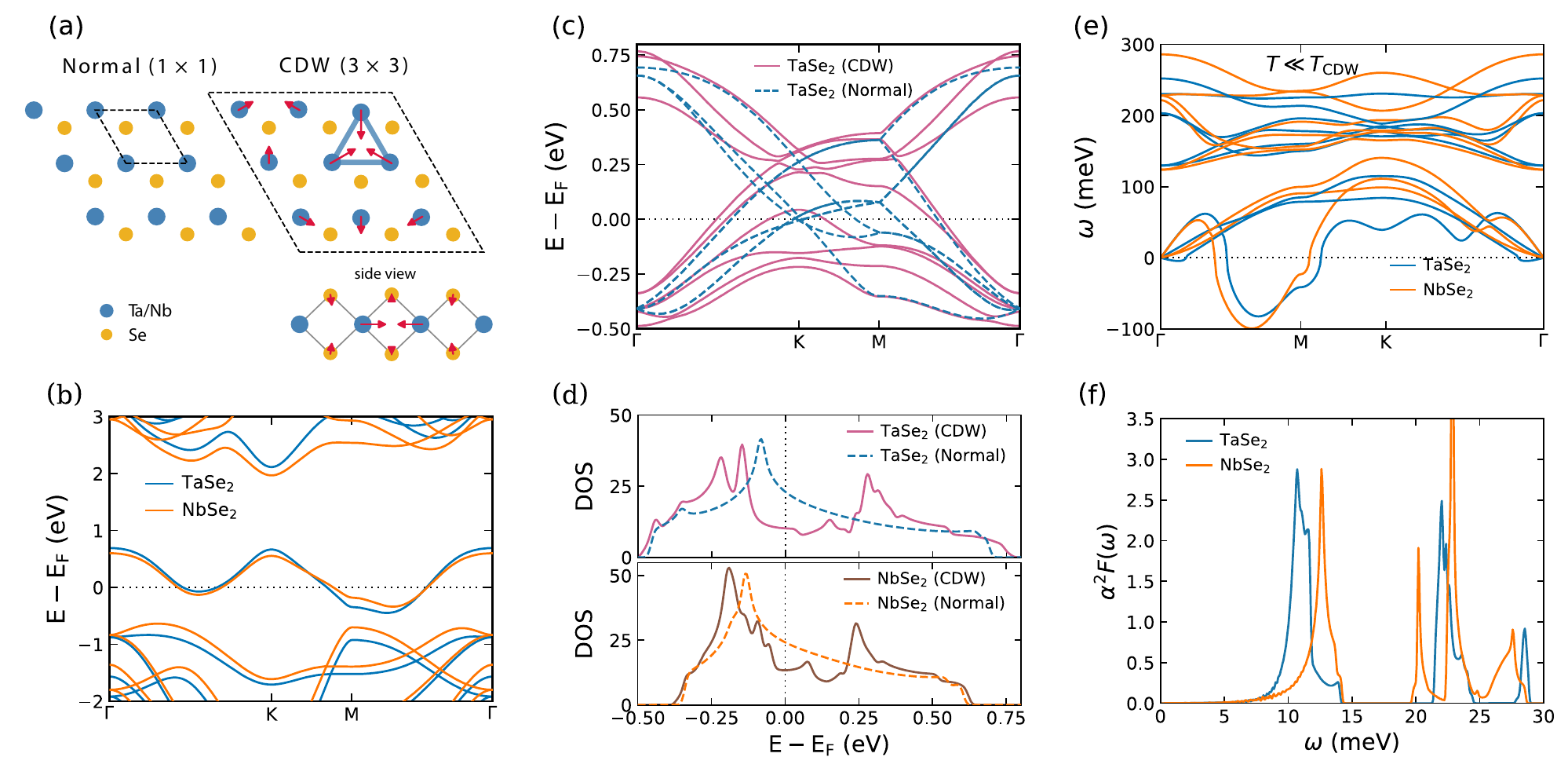}
\caption{Structural, electronic, and vibrational properties of monolayer
\TaSe{} and \NbSe{}. (a) Top views of the normal $1\times1$ and the hollow-centered $3\times3$ CDW structures of \TaSe{} at 100~K, and side view of the CDW structure; arrows: atomic displacements, magnified 15 times.
(b) Band structures of \TaSe{} (blue) and \NbSe{} (orange) in the normal
phase. (c) Band structure of \TaSe{} in the normal (dashed) and CDW (solid)
phases in the Brillouin zone of the $3\times3$ supercell. (d) Density of states (DOS) of \TaSe{} (top) and
\NbSe{} (bottom) in the normal and CDW phases. 
Dotted lines mark the Fermi level, $E_F=0$.
(e) Harmonic phonon dispersions of the normal phase for $T\ll \Tcdw$, showing the soft mode near
$q_{\mathrm{CDW}}=\tfrac{2}{3}\Gamma\mathrm{M}$. (f) Eliashberg spectral
functions $\alpha^2F(\omega)$ of the normal phase at $T=1600$~K
($T\gg\Tcdw$).}
\label{fig1}
\end{figure}

Figure~\ref{fig1}a shows the undistorted $1\times1$ (normal) and the
$3\times3$ CDW structures, where arrows show the periodic lattice distortions leading to the hollow-centered reconstruction \cite{Lian2023}. In the normal phase (Figure~\ref{fig1}b), both
monolayers host a single, half-filled Ta/Nb $d_{z^2}$-derived band crossing
the Fermi level, separated from the remaining bands, as is typical of
metallic group-V TMDs \cite{Andersen2013,Cudazzo2013}. The CDW folds and
splits this band (Figure~\ref{fig1}c), opening pseudogaps around $E_F$. The
gap edges give rise to van Hove-like singularities, so that the single DOS
peak of the normal phase near $E_F$ splits into two peaks below and above the
Fermi level (Figure~\ref{fig1}d). This splitting, and hence the CDW-induced
reconstruction of the low-energy states, is markedly stronger in \TaSe{} than
in \NbSe{}, in line with photoemission results showing that the CDW affects
the quasiparticle spectra of bulk \TaSe{} much more than those of \NbSe{}
\cite{Valla2004}.

Harmonic DFPT \cite{Baroni2001} gives a soft acoustic mode near $q_{\mathrm{CDW}}=\tfrac23\Gamma\mathrm{M}$ in both normal phases (Figure~\ref{fig1}e), which drives the $3\times3$ distortion; the CDW structures are obtained by relaxing the atomic positions in the $3\times3$ supercell. We use electronic temperature to vary the distortion, with normalization scales $\Tcdw=1050$~K (\TaSe{}) and 850~K (\NbSe{}). The structural data bracket the disappearance of the distortion between 1050--1100 and 850--900~K, respectively (Supporting Information, Section~S2). These scales are not physical transition temperatures: anharmonic ionic fluctuations substantially lower the transition temperature relative to electronic-smearing estimates \cite{Bianco2020,Zhou2020,Benic2025,Benic2026}. Thus, $T/\Tcdw$ represents the calculated evolution of the order parameter (atomic displacements) and permits qualitative comparison with experiment. The low-temperature values of $\eta$, $\Omega$, and $C$ are unaffected by this normalization.

\paragraph{CDW-induced interband excitations.}

\begin{figure}[!h]
\centering
\includegraphics[width=0.95\textwidth]{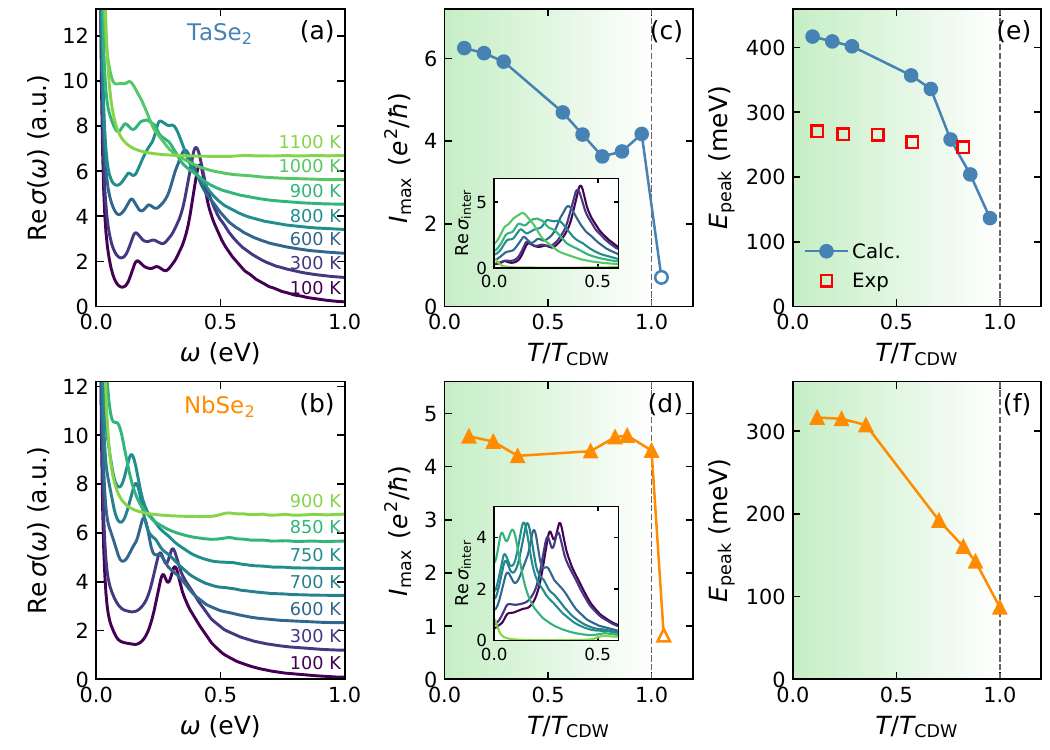}
\caption{Temperature-dependent optical conductivity of monolayer \TaSe{} and
\NbSe{} across the CDW transition. (a,b) Real part of the optical conductivity,
$\mathrm{Re}\,\sigma(\omega)$, at different temperatures (vertically offset). (c,d) Maximum
intensity $I_{\max}$ of the dominant CDW-induced peak versus reduced
temperature $T/\Tcdw$, taken as the maximum of interband conductivity
$\mathrm{Re}\,\sigma_{\mathrm{inter}}$ between 0.05 and 0.6~eV (above $\Tcdw$,
where no CDW peak exists, the maximum of $\mathrm{Re}\,\sigma_{\mathrm{inter}}$,
reached at $\omega\to0$); insets show
$\mathrm{Re}\,\sigma_{\mathrm{inter}}(\omega)$ for $\omega$ from 0 to 0.6~eV
at the temperatures of (a,b). (e,f) Energy of the dominant peak,
$E_{\mathrm{peak}}$, in the CDW phase. The harmonic transition temperatures are $\Tcdw=1050$~K (\TaSe{}) and 850~K
(\NbSe{}). Red open squares in (e): CDW excitation energy
measured for 2H-\TaSe{} films \cite{Song2021}. Green shading marks the CDW
phase.}
\label{fig2}
\end{figure}

The CDW reconstruction leaves a clear fingerprint in the optical response
(Figure~\ref{fig2}). Below $\Tcdw$, two peaks emerge in
$\mathrm{Re}\,\sigma(\omega)$ of both monolayers in the mid-infrared, on top
of the Drude response; their interband origin is evident from
$\mathrm{Re}\,\sigma_{\mathrm{inter}}$ (insets of Figure~\ref{fig2}c,d).
They correspond to transitions across the CDW pseudogaps between the
split DOS peaks of Figure~\ref{fig1}d. On heating, the CDW peaks lose weight,
soften, and disappear above $\Tcdw$ (Figure~\ref{fig2}c--f): the energy of
the dominant peak decreases from $\approx$420 to $\approx$140~meV in \TaSe{}
(at $T/\Tcdw=0.95$) and from $\approx$320 to $\approx$90~meV in \NbSe{} (at
$\Tcdw$), mirroring the closing of
the CDW gap. Infrared measurements on 2H-\TaSe{} films identified a CDW
excitation at $\approx$270~meV at low temperature \cite{Song2021}
(Figure~\ref{fig2}e). The calculated monolayer excitation lies higher and
softens more strongly on approaching the transition than the measured one,
which shifts only weakly up to $T_{\mathrm{CDW}}$. Our calculations do not include the electron--hole interaction, which in CDW systems renormalizes and redshifts the low-energy excitations across the CDW gap \cite{Novko2025TiSe2}. Together with the harmonic description, which overestimates the CDW distortion, and the different dimensionality and CDW structure of monolayer and multilayer samples \cite{Lin2020}, this accounts for the higher calculated energy, and the overall agreement is reasonable.

\paragraph{Plasmon--CDW anticrossing.}

\begin{figure}[!h]
\centering
\includegraphics[width=0.95\textwidth]{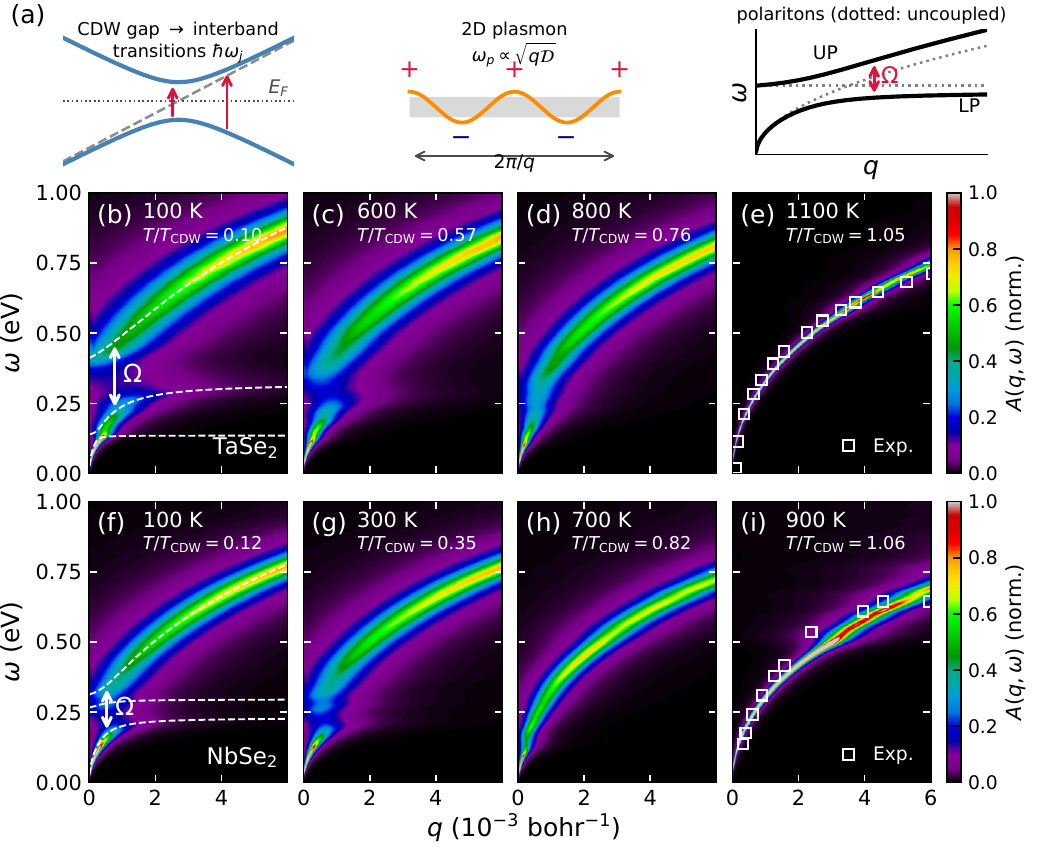}
\caption{Plasmon--CDW polaritons in monolayer \TaSe{} and \NbSe{}. (a)
Schematic: the CDW gap creates interband transitions $\hbar\omega_j$ (left),
which couple to the 2D plasmon, a charge-density oscillation of the layer
(middle), and form upper (UP) and lower (LP) polariton branches separated by
the Rabi splitting $\Omega$ (right; dotted: uncoupled modes). (b--i) Spectral
function $A(q,\omega)$ of \TaSe{} at (b--e) $T=100$, 600, 800, and 1100~K and
of \NbSe{} at (f--i) $T=100$, 300, 700, and 900~K (normalized for each panel).
Dashed lines in (b,f): polariton branches of the coupled-mode model (Drude
plasmon plus two CDW oscillators) fitted to $A(q,\omega)$; arrows: Rabi splitting
$\Omega$ at the momentum of minimal branch separation. Open squares in (e,i):
plasmon dispersion of 2H-\TaSe{} and 2H-\NbSe{}
\cite{Song2021}.}
\label{fig3}
\end{figure}

The interband excitations of the CDW phase couple to the 2D plasmon
(Figure~\ref{fig3}a). The CDW gap provides interband transitions at
$\hbar\omega_j$, and the plasmon, a collective charge oscillation of the
layer, disperses through these energies as $q$ increases. Where the two
cross, they hybridize into upper and lower polariton branches separated by
the Rabi splitting $\Omega$. Figure~\ref{fig3}b--i shows the spectral function
$A(q,\omega)\propto\mathrm{Im}\,\tilde{\pi}_{xx}(q,\omega)/\omega$,
obtained from the screened current--current response function
$\tilde{\pi}_{xx}$ \cite{Novko2017}, versus momentum and temperature (i.e., for each distorted structure within CDW phase as shown in Figure S2). In the normal phase
(Figure~\ref{fig3}e,i), both monolayers host a single 2D plasmon whose
$\sqrt{q}$-like dispersion flattens at larger $q$ because of interband
screening, the universal behavior of quasi-2D metals
\cite{daJornada2020,Song2021}. The calculated normal-phase dispersions agree well with those measured for both materials \cite{Song2021}.
Deep in the CDW phase (Figure~\ref{fig3}b,f),
the single plasmon branch is replaced by three branches, because the plasmon
anticrosses both CDW interband peaks of Figure~\ref{fig2}. In \TaSe{}, the
lowest, plasmon-like branch bends over below the lower CDW peak
($\approx$0.17~eV in $\mathrm{Re}\,\sigma$); a middle branch emerges from that peak and flattens at
$\approx$0.31~eV at large $q$; and the upper branch starts at the main CDW
peak ($\approx$0.42~eV) and acquires plasmon character at larger $q$. The
weak, nearly flat feature near 0.3~eV is therefore not a bare CDW excitation
but the middle hybrid branch, trapped between the two CDW resonances. These
avoided crossings, reproduced by the coupled-mode model discussed below
(dashed lines in Figure~\ref{fig3}b,f), support the hybrid-mode interpretation. As the temperature rises
(Figure~\ref{fig3}c,d,g,h), the gap between the branches narrows, the
lower branch loses weight, and the dispersion recovers the single-branch
form of the normal phase above $\Tcdw$. Because the CDW excitations are
single-particle transitions across the reconstructed gap rather than
the collective amplitude mode, the hybrid branches can be viewed as
plasmon--interband polaritons whose interband partner exists only in the
ordered phase. These interband CDW excitations probably have a strong excitonic character, as in TiSe$_2$ \cite{Novko2025TiSe2}.

\paragraph{Plasmon energy and damping across the transition.}

\begin{figure}[!tbp]
\centering
\includegraphics[width=0.6\textwidth]{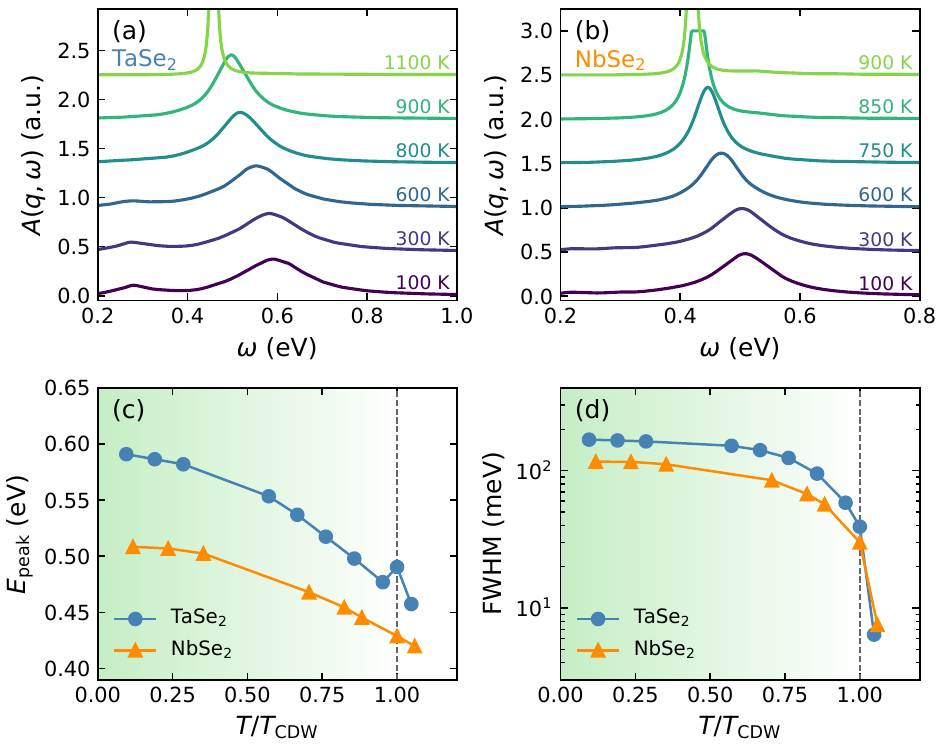}
\caption{Temperature dependence of the plasmon at fixed momentum
$q=2\times10^{-3}$~bohr$^{-1}$. (a,b) Spectral functions $A(q,\omega)$ of
(a) \TaSe{} and (b) \NbSe{} at selected temperatures (vertically offset).
(c) Energy and (d) FWHM (from Lorentzian fits) of the upper (plasmon-like)
peak versus $T/\Tcdw$. Green shading: CDW phase.}
\label{fig4}
\end{figure}

At fixed momentum $q=2\times10^{-3}$~bohr$^{-1}$ (Figure~\ref{fig4}), the
CDW-phase spectra show the upper polariton together with a weak lower
polariton near 0.28~eV (\TaSe{}). On temperature increase (i.e., reducing the size of the CDW atomic distortions), the upper peak redshifts from
0.59 to 0.46~eV in \TaSe{} and from 0.51 to 0.42~eV in \NbSe{}, and it narrows
from 168 to 6~meV and from 116 to 8~meV, respectively, because the
CDW-induced interband transitions that overlap with the plasmon lose weight and no longer provide Landau damping (decomposition of plasmon to electron-hole pairs). Both effects are larger in \TaSe{}, reflecting
its stronger electronic reconstruction. The small normal-phase widths reflect
the constant 5~meV broadening used in all response calculations, while the
phonon-assisted damping is discussed below.

\begin{figure}[!h]
\centering
\includegraphics[width=0.65\textwidth]{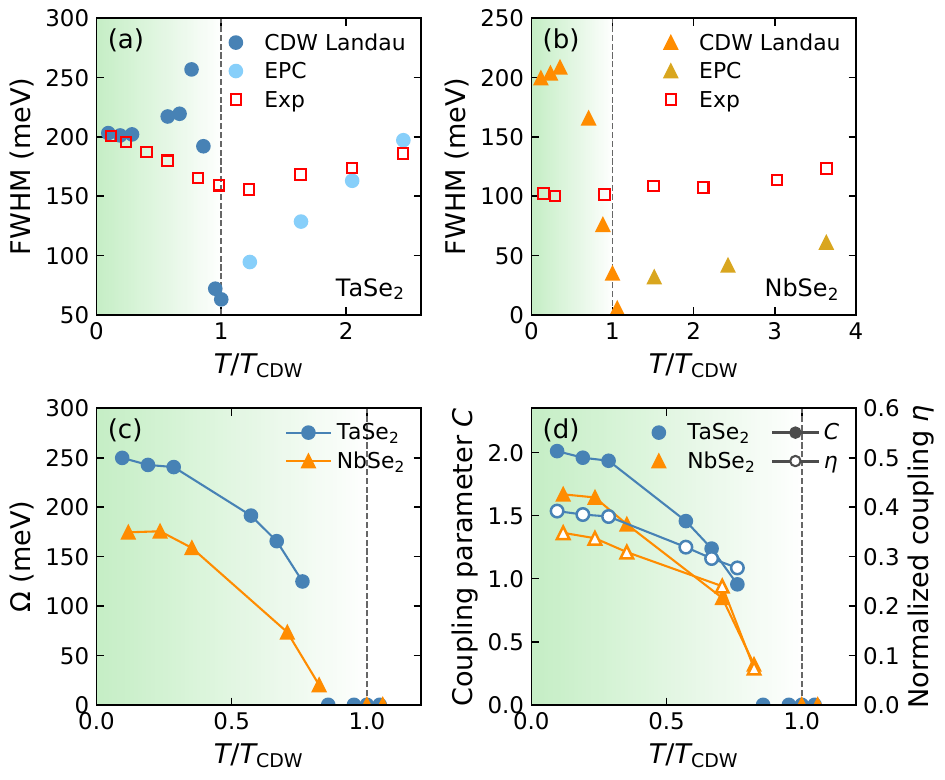}
\caption{Plasmon damping and plasmon--CDW coupling versus reduced temperature.
(a,b) FWHM of the plasmon in (a) \TaSe{} and (b) \NbSe{} at the momentum of
minimal mode separation: CDW interband (Landau) damping below $\Tcdw$ and
electron--phonon coupling (EPC) above it. Red squares: linewidths measured for
2H-\TaSe{} and 2H-\NbSe{} nanoribbons \cite{Song2021}. Above $\Tcdw$, the EPC and measured linewidths are plotted versus $T/T_{\mathrm{CDW}}^{\mathrm{exp}}$, with the bulk transition temperatures $T_{\mathrm{CDW}}^{\mathrm{exp}}=122$~K (\TaSe{}) and 33~K (\NbSe{}). (c) Rabi splitting $\Omega$, the minimal separation of the
polariton branches of the coupled-mode fit to $A(q,\omega)$; $\Omega=0$ denotes an unresolved splitting where
$A(q,\omega)$ shows a single branch; it does not establish zero microscopic coupling. (d) Coupling parameter $C$ (filled
symbols, solid lines, left axis; $C>1$: resolved splitting criterion) and normalized
coupling $\eta$ from the same fit (open symbols, right axis;
$\eta>0.1$: ultrastrong coupling). Green shading: CDW phase. }
\label{fig5}
\end{figure}

Figure~\ref{fig5}a,b compares two separately evaluated damping contributions: interband broadening (Landau damping) in the CDW spectra and phonon-assisted scattering in the normal phase. In \TaSe{}, the former decreases from approximately 200--260~meV to 63~meV as the distortion disappears, whereas the normal-phase EPC rate rises from approximately 95 to 200~meV over the plotted range (Supporting Information, Figure~S1). Their opposing trends provide a qualitative explanation for the nonmonotonic linewidth measured in 2H-\TaSe{} thin films \cite{Song2021}. They do not constitute a calculation of the total linewidth through the transition. Namely, CDW-phase EPC, disorder, and substrate effects are omitted, due to numerical feasibility. However, we argue that the EPC contribution for $T<T_{\rm CDW}$ is most probably below the lowest value for the normal phase, due to opening of a pseudogap and reduced Fermi-level DOS which could suppress electron-phonon scattering channels in the CDW phase \cite{torbatian2024plasmon}.

For \NbSe{}, the calculated interband broadening also decreases as the distortion weakens, whereas measured film linewidths increase monotonically \cite{Song2021}. The different CDW reconstruction in monolayer and bulk-like samples \cite{Xi2015,Valla2004} may contribute to this difference. Experimental tests on monolayers and a consistent treatment of EPC across the transition are needed to establish the total linewidth evolution.

\paragraph{Ultrastrong coupling.}

To quantify the coupling, we describe the polariton branches with a
coupled-mode model. Neglecting damping, we write the low-energy conductivity as a
Drude term plus Lorentz oscillators for the CDW interband peaks,
\begin{equation}
\sigma(\omega)=\frac{i\mathcal{D}}{\omega}
+\sum_j\frac{i\mathcal{S}_j\,\omega}{\omega^{2}-\omega_j^{2}},
\label{eq:sigma}
\end{equation}
where the oscillator strengths $\mathcal{D}$ and $\mathcal{S}_j$ of the plasmon
and the CDW peaks are their spectral weights, $\int_0^\infty\mathrm{Re}\,\sigma\,d\omega=\pi\mathcal{D}/2$ and
$\pi\mathcal{S}_j/2$, respectively. With the 2D Coulomb interaction and a
background dielectric function $\varepsilon_b$ that accounts for the remaining
interband screening and the environment, the longitudinal modes for a single
CDW peak satisfy
\begin{equation}
\bigl(\omega^2-\omega_p^2\bigr)\bigl(\omega^2-\tilde\omega_j^2\bigr)
=\omega_p^2\Lambda_j^2 ,
\label{eq:hopfield}
\end{equation}
with the bare plasmon $\omega_p^2=2\pi q\mathcal{D}/\varepsilon_b$,
$\Lambda_j^2=2\pi q\mathcal{S}_j/\varepsilon_b$, and the
depolarization-shifted CDW excitation
$\tilde\omega_j^2=\omega_j^2+\Lambda_j^2$. Eq.~\eqref{eq:hopfield} has the
form of two coupled oscillators beyond the rotating-wave approximation, with an explicit depolarization shift \cite{FriskKockum2019}. At resonance,
$\omega_p=\tilde\omega_j\equiv\omega_0$, the coupling is $g_j=\Lambda_j/2$ and
the polariton frequencies are $\omega_\pm=\omega_0\sqrt{1\pm2\eta_j}$, with the
normalized coupling
\begin{equation}
\eta_j=\frac{g_j}{\omega_0}=\frac{1}{2}\sqrt{\frac{\mathcal{S}_j}{\mathcal{D}}}.
\label{eq:eta}
\end{equation}
At resonance, the common Coulomb and screening factors cancel. This result applies within the local model at fixed intrinsic spectral weights and for a common nondispersive screening factor; it does not imply that $g(q)$ is momentum independent.
Physically, $\eta$ measures the oscillator strength of the CDW excitation
relative to that of the plasmon.

We determine $\eta$ by fitting Eq.~\eqref{eq:hopfield}, generalized to a Drude
term and two CDW oscillators, to the maxima of $A(q,\omega)$ at each
temperature (dashed lines in Figure~\ref{fig3}b,f; Supporting Information,
Sections~S3 and S4).
The fit reproduces all polariton branches within 7--9~meV. Two oscillators are
needed to capture the weak low-energy branch of \TaSe{} and the CDW doublet of
\NbSe{}. Treating the weak \TaSe{} oscillator as additional free carriers for
the main resonance, and the \NbSe{} doublet as one coupled excitation, we
obtain $\eta=0.39$ (\TaSe{}) and 0.35 (\NbSe{}) at the lowest temperature. A gap-edge estimate that avoids explicit weight partitioning gives 0.39 and 0.44 (Section~S5); its conversion to $g/\omega_0$ still relies on an effective oscillator description. Because the
CDW response consists of several structures rather than a single oscillator,
$\eta$ depends on how they are grouped; varying this grouping gives
$\eta=0.32$--0.53. We therefore describe the coupling as being of order 0.4, with a systematic dependence on the chosen representation rather than a statistical error bar. All tested estimates exceed the conventional USC threshold. This is comparable to the strongest couplings
of molecular and intersubband excitations in engineered microcavities
\cite{FriskKockum2019,Gambino2014,Askenazi2017}, but it involves a plasmon and CDW-induced interband excitations of the same atomically thin crystal and needs no
resonator (Section~S6).

The polaritons are also spectrally resolved. The minimal separation of the two
branches of the fit, the Rabi splitting, is $\Omega=250$~meV in \TaSe{} (at
$q\approx0.8\times10^{-3}$~bohr$^{-1}$) and 175~meV in \NbSe{} (at
$q\approx0.5\times10^{-3}$~bohr$^{-1}$) (Figures~\ref{fig3}b,f
and~\ref{fig5}c). Reading the branches directly from the maxima of
$A(q,\omega)$, without a model, agrees within 10~meV in the well-resolved low-temperature regime (Section~S4). From Lorentzian fits of
$A(q,\omega)$ at the same momentum, the upper and lower branches have
linewidths of 177 and 71~meV (\TaSe{}) and 178 and 31~meV (\NbSe{}), giving
$C=\Omega/[(\gamma_{+}+\gamma_{-})/2]=2.0$ and 1.7, respectively
(Figure~\ref{fig5}d) \cite{Meng2025,Torma2015}. The parameters characterize different aspects of the response: $\eta$ compares coupling with a reference frequency, while $C$ compares the splitting with the mean FWHM. Here $C>1$ is an operational criterion for spectral resolution. As a sensitivity test, adding 95~meV (\TaSe{}) or 32~meV (\NbSe{}) -- the respective normal-phase EPC estimates near the transition -- to each branch linewidth gives $C\approx1.1$ and 1.3. This scenario suggests tolerance to additional damping, but does not calculate the missing CDW-phase EPC contribution. 

On temperature increase, the CDW peaks soften and broaden, and thus $\Omega$, $C$, and $\eta$
decrease together (Figure~\ref{fig5}c,d). \TaSe{} remains strongly coupled up
to $T/\Tcdw\approx0.67$ ($\Omega=166$~meV, $C=1.2$, $\eta=0.30$), reaches
$C\approx1$ at $T/\Tcdw\approx0.76$, and its gap closes above
$T/\Tcdw\approx0.8$. In \NbSe{}, $C$ drops below one near $T/\Tcdw\approx0.7$,
and at $T/\Tcdw\approx0.8$ only a weak CDW resonance remains ($\eta=0.07$).
The spectral weights of $\sigma(\omega)$ show why (Section~S7). The CDW moves about half of the Drude weight $\mathcal{D}$ into
the interband transitions, $\mathcal{D}+\mathcal{S}$ matching the normal-phase Drude weight within
6--7\% over the chosen integration window, and the total CDW weight $\mathcal{S}$ changes little up to
$T/\Tcdw\approx0.8$. Rather than disappearing, the CDW weight shifts to lower
energies and spreads out, so that less of it couples to the plasmon above the
polariton gap, and the response evolves continuously into the single plasmon
of the normal phase. The computed response is thus tunable through the CDW distortion. Strain \cite{Chiu2025}, doping \cite{Zhou2020}, and nonthermal excitation \cite{Benic2025} offer possible additional controls, whose effects on the hybrid modes remain to be calculated or observed experimentally.

The two compounds differ in an instructive way. The more pronounced splitting
of the near-$E_F$ DOS in \TaSe{} (Figure~\ref{fig1}d) pushes its main CDW
resonance to higher energy (0.42 versus 0.32~eV), which yields the larger Rabi
splitting and coupling parameter. Part of its CDW response, however, sits in
weak low-energy structures that act as additional free carriers, so that the
relative oscillator strength, and thus $\eta$, is similar in both compounds.
The weak coupling seen in 2H-\TaSe{} films \cite{Song2021} suggests a weaker
CDW resonance and larger extrinsic damping than in our calculation
(Figure~\ref{fig2}e).

To illustrate experimental access, Sections~S8 and S9 consider a nondispersive dielectric environment and electrostatically coupled stacks with the monolayer conductivity held fixed \cite{Geick1966,Golenic2024}. In the nonretarded limit, these models only shift the anticrossing momentum and leave $\Omega$ and $\eta$ unchanged. Retardation (direct coupling to light) reduces the observable splitting as thicker stacks approach the light line, while the fitted $\eta$ stays at $\approx0.4$. These are conditional model predictions: substrate-induced electronic changes, interlayer hybridization, thickness-dependent CDW order, and hBN phonon resonances are omitted. Monolayer growth and exfoliation \cite{Ryu2018,Ugeda2016,Xi2015} provide routes to tests by infrared nanoscopy or momentum-resolved EELS \cite{Kogar2017,Lin2022}; ribbon arrays offer complementary far-field access \cite{Song2021}.

\paragraph{Conclusions.}
CDW reconstruction in monolayer 1H-\TaSe{} and 1H-\NbSe{} creates mid-infrared interband excitations that hybridize with the intrinsic 2D plasmon into resolved polaritons. Both monolayers reach $\eta\approx0.4$ (0.39 and 0.35), deep in the ultrastrong-coupling regime without any cavity, with Rabi splittings of 250 and 175~meV that exceed the mean linewidths. Alternative representations of the CDW response change $\eta$ only within 0.32--0.53, always far above the ultrastrong threshold. As the calculated distortion weakens, the resolved splitting and interband damping decrease. These results identify CDW order as an intrinsic, tunable route to ultrastrong plasmon coupling in atomically thin metals and motivate experimental studies of tunable mid-infrared response and thermal radiation \cite{Zhou2024}.

\section*{Methods}
First-principles calculations were performed with \textsc{Quantum ESPRESSO}
\cite{Giannozzi2009} using the PBE generalized-gradient approximation. 
The plane-wave kinetic-energy cutoff was set to 80~Ry. The monolayer  TaSe$_2$ and NbSe$_2$ structures were modeled using periodic boundary conditions, with a vacuum spacing of 20~\AA{} along the out-of-plane direction to minimize interactions between periodic images. The optimized in-plane lattice constants were $a=3.4679$~\AA{} for TaSe$_2$ and $a=3.4707$~\AA{} for NbSe$_2$. The Brillouin zone of the $3\times3$ supercell was sampled using a $6\times6\times1$ Monkhorst--Pack k-point mesh. Fermi--Dirac smearing was employed, with the electronic temperature $T$ ranging from 100 to 1100~K for TaSe$_2$ and from 100 to 900~K for NbSe$_2$. Phonons and EPC were obtained from DFPT
\cite{Baroni2001} and interpolated with maximally localized Wannier functions
\cite{Mostofi2008} in EPW \cite{Ponce2016}. The optical conductivity and
plasmon spectra were calculated with the current--current linear-response
formalism for quasi-2D crystals \cite{Novko2016,Novko2017,torbatian2024plasmon},
in which the screened current--current response tensor $\tilde{\pi}$ follows
from a Dyson equation in the random-phase approximation with the Coulomb
interaction restricted to the slab, and
$A(q,\omega)\propto\mathrm{Im}\,\tilde{\pi}_{xx}(q,\omega)/\omega$. The
optical conductivity is $\sigma(\omega)=(i/\omega)\pi_{xx}(\omega)$ and is
decomposed into intraband and interband parts. All conductivities and
spectral functions, below and above $\Tcdw$, were calculated with a constant
phenomenological broadening of 5~meV. The phonon-assisted contribution to the
plasmon damping in the normal phase was obtained separately from the
scattering rate $1/\tau_{\mathrm{ph}}$ computed from $\alpha^2F(\omega)$
\cite{Novko2017} and is shown as the EPC linewidth in Figure~\ref{fig5}a,b.
Since the plasmon energies of interest lie far above the phonon energies,
$1/\tau_{\mathrm{ph}}$ was evaluated in the high-energy limit,
$1/\tau_{\mathrm{ph}}(\omega\to\infty,T)$, using the finite-temperature
expression of ref~\citenum{Novko2021NJP}. In the CDW phase, EPC was not evaluated,
since converged phonon calculations in the $3\times3$ supercell are not
feasible. The Rabi
splitting was taken as the minimal separation of the upper and lower polariton
branches of a coupled-mode fit (Drude term and two CDW oscillators) to the
maxima of $A(q,\omega)$, which also gives $\eta$, and the branch linewidths
from two-Lorentzian fits of $A(q,\omega)$ at that momentum. Full details are given in the Supporting
Information, Sections~S1, S3, and S4.

\begin{suppinfo}
Computational details and phonon-induced plasmon decay rate; CDW order parameter (atomic displacements) versus
temperature; coupled-mode description and derivation of Eq.~(\ref{eq:eta});
coupled-mode fits of the polariton dispersion at all temperatures, with Rabi
splittings, linewidths, and coupling parameters; estimates of $\eta$ and
their sensitivity to the decomposition; comparison of $\eta$ with other
ultrastrongly coupled systems; decomposition of $\sigma(\omega)$ and spectral
weights versus temperature; hBN-encapsulated monolayers; multilayers built
from the monolayer response, including retardation.
\end{suppinfo}

\begin{acknowledgement}
D.N. acknowledges financial support from the Croatian Science Foundation
(Grant nos.\ IP-2025-02-5926 and UIP-2025-02-5952), from the project
``Podizanje znanstvene izvrsnosti Centra za napredne laserske tehnike
(CALTboost)'' financed by the European Union through the National Recovery
and Resilience Plan 2021--2026 (NRPP), and from the European Regional
Development Fund for the project ``Materials for clean energy, advanced
sensors and quantum technologies'' (Grant no.\ PK.1.1.10.0002). Z.T. acknowledges financial support from the Iran Science Elites Federation.
\end{acknowledgement}

\section*{Notes}
The authors declare no competing financial interest.

\bibliography{references}

\end{document}